\documentclass[11pt]{article}

\usepackage[a4paper,margin=1in]{geometry}
\usepackage[export]{adjustbox}
\usepackage{amsmath,amssymb}
\usepackage{siunitx}
\usepackage{graphicx}
\usepackage[numbers,sort&compress]{natbib}

\title{A closed-form solution for the maximum spreading of an impacting drop}

\author{Dmitry Zharikov$^{1}$, Maxim Piskunov$^{2,3}$, and Dmitry Kolomenskiy$^{4}$\\[4pt]
\small $^{1}$Department of Numerical Mathematics and Programming, \\ \small Moscow Aviation Institute (National Research University), Moscow, Russia\\
\small $^{2}$School of Advanced Manufacturing Technologies, \\ \small Tomsk Polytechnic University, Tomsk, Russia\\
\small $^{3}$Institute of Natural and Technical Sciences, \\ \small Surgut State University, Surgut, Russia\\
\small $^{4}$Center for Materials Technologies, \\ \small Skolkovo Institute of Science and Technology, Moscow, Russia\\[4pt]
\small Correspondence: D. Kolomenskiy, \texttt{d.kolomenskiy@skoltech.ru}}

\date{}

\begin{document}
\maketitle

\begin{abstract}
A new concise expression for the maximum spreading factor of an impacting drop is derived from a reduced-order model that accounts for inertia, viscous friction and Taylor--Culick retraction. The formula recovers the expected asymptotic limits, and its two empirical coefficients are calibrated against Navier--Stokes simulations.
\end{abstract}

\section{Introduction and problem statement}
\label{sec:intro}



\begin{figure}
  \centerline{\hfill\includegraphics[scale=1,valign=t]{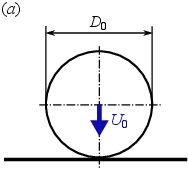}\hfill
\includegraphics[scale=1,valign=t]{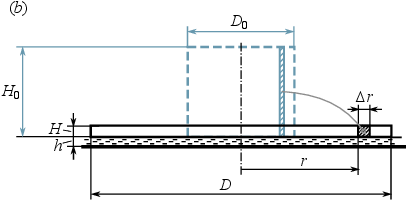}\hfill}
  \centerline{\includegraphics[scale=1,valign=t]{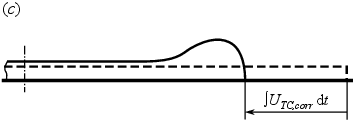}\quad\quad\includegraphics[scale=0.64,valign=t]{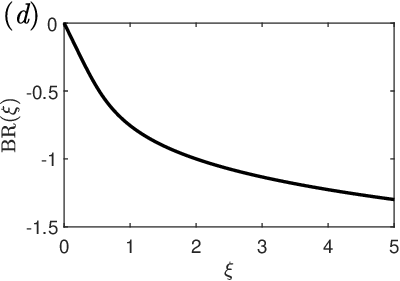}}
  \caption{Schematic drawings of the impacting drop problem and the reduced theoretical
  model. (a)~A droplet of diameter \(D_0\) impacts a flat substrate with
  velocity \(U_0\) normal to the substrate. (b)~Flattening-pancake approximation. (c)~Taylor--Culick retraction of the
  spreading rim superposed on the flattening pancake. (d)~Plot of the Bring radical function \(\mathrm{BR}(\xi)\), defined as the unique real
  root of \(x^5+x+\xi=0\).}
\label{fig:schemes}
\end{figure}

The spreading of an impacting drop is one of many deceptively simple perpetual problems in fluid mechanics. First high-speed imagery of drop-on-solid collisions traces back to \cite{Worthington_1876_rsp,Worthington_1908_book}.
Newest contributions include data from thousands of video sequences \citep{Moze_2025_dib} and novel theoretical treatment \citep{Sanjay_2025_prl}.
The idealized mechanical formulation is illustrated in figure~\ref{fig:schemes}(\textit{a}): a spherical liquid drop of diameter $D_0$ approaches a flat
substrate with velocity $U_0$ immediately before impact. How the shape evolves after impact depends on many factors, but most scenarios involve a stage of 
flattening and spreading of the liquid to a certain maximum diameter $D_{\max}$.
The latter can be measured relatively easily and is relevant to
applications such as coating. Consequently, the spreading ratio
$\beta_{\max}=D_{\max}/D_0$ has become an important benchmarking parameter in
theoretical modelling.
Various empirical and theoretical formulas have been proposed, as reviewed by \cite{Rein_1993_fdr,Ukiwe_2005_langmuir,Yarin_2006_arfm,Josserand_2016_arfm}, expressing $\beta_{\max}$ as a function of the
Weber and Reynolds numbers,
\begin{equation}
We = \frac{\rho D_0 U_0^2}{\gamma}, \quad Re = \frac{U_0 D_0}{\nu},
\end{equation}
respectively, where $\gamma$ is the surface tension and $\nu$ is the kinematic viscosity coefficients, $\rho$ is the density of the liquid,
and in some cases including a dependence on the contact angle $\theta$. The effects of gravity and the surrounding gas are generally not included explicitly. 

\cite{Josserand_2016_arfm}
pointed out that, because the spreading diameter varies by less than an order of magnitude
over the relevant parameter ranges, all of the proposed formulas for $\beta_{\max}$ agree
quantitatively with experiments and simulations. This makes asymptotic power-law scalings
difficult to identify and the dominant physical mechanisms difficult to disentangle.
Extensive theoretical analyses of the flow based on the Navier--Stokes equations \citep{Roisman_2002_rspa,Roisman_2009a_pof,Roisman_2009b_pof,Eggers_2010_jfm} have provided a thorough understanding of the flow in the spreading lamella. However, the complexity and level of detail of these descriptions make it difficult to formulate a concise expression for $\beta_{\max}$.
Machine learning approaches of the moment offer excellent approximation accuracy \citep{Tembely_2022_proc,Panjan_2026_sci}, but they involve many adjustable parameters and do not unravel asymptotic behavior.

There are two ideal regimes \citep{Madejski_1976_ijhmt}. In the purely viscous limit, where surface tension is negligible, the maximum spreading factor is determined by a balance between the initial kinetic energy and viscous dissipation, yielding $\beta_{max} \sim Re^{1/5}$. In the purely inertial limit, where viscosity is negligible, equating the initial kinetic energy with the surface energy at the maximum spreading radius predicts $\beta_{max} \sim We^{1/2}$. Constructing a model that would simultaneously recover both asymptotic limits, follow from the fundamental laws of mechanics, admit a concise closed-form expression, and agree with the bulk of existing experimental measurements, remains a challenge.

Here, we focus on the moderate-to-large $We$ and $Re$ regimes, in which $\beta_{max}$ is appreciably greater than unity.
Axial symmetry is enforced to suppress splashing, so that the asymptotic behavior associated with pure spreading can be examined over a long range of $We$ and $Re$. Gravity is neglected, and the substrate is assumed to be hydrophobic.
We derive a concise theoretically-driven formula
\begin{equation}\label{eq:main_result}
\frac{D_{max}}{D_0} = \beta_{max}(We,Re,\theta) = \frac{4 \alpha^5 + \Pi_1}{5 \alpha^4 + \Pi_2},
\end{equation}
where
\begin{equation}\label{eq:pi1pi2}
\Pi_1 = 1+ \frac{5}{2} p_1 Re, \quad \Pi_2 = \frac{5 p_2}{Oh} \sqrt{\frac{1-\cos{\theta}}{2}}, \quad \alpha=\left( \left(\frac{\Pi_1}{\Pi_2}\right)^{-2}+\Pi_1^{-\frac{2}{5}} \right)^{-\frac{1}{2}},
\end{equation}
with two empirical coefficients 
\begin{equation}\label{eq:p1p2}
p_1=0.219, \quad p_2=0.368,
\end{equation}
and the Ohnesorge number defined as
\begin{equation}\label{eq:oh}
Oh = \sqrt{We}/Re. 
\end{equation}
The above is an approximation to a special-function solution, as explained in Section~\ref{sec:theory}. To determine the coefficients \eqref{eq:p1p2}, we set up numerical simulations and use the least-square fitting described in Section~\ref{sec:cfd}. 
Section~\ref{sec:conclu} concludes the paper.

\section{A rudimentary theoretical model}\label{sec:theory}

\subsection{Flattening pancake}

Let us construct a minimal model that neglects spatial derivatives and therefore leads to the initial-value problem for an ordinary differential equation (ODE). More detailed modelling based on fuller versions of the fluid-dynamics equations, notably by \cite{Roisman_2009a_pof,Roisman_2009b_pof} and \cite{Eggers_2010_jfm}, has already established which effects dominate the droplet-spreading dynamics. We therefore retain only these effects.
Our approach can be viewed as a loose spatial averaging or tracking of only one representative Lagrangian element on the periphery (the dashed region shown in figure~\ref{fig:schemes}\textit{b}). 

We focus first on the balance between inertia and viscous friction at the substrate.
In place of a liquid droplet, we consider a dense cylindrical pancake of diameter $D$ and height $H$, as illustrated in figure~\ref{fig:schemes}(\textit{b}). The pancake is allowed to flatten, but it is constrained to conserve its volume and to remain a circular disk. Thus, $D(t)$ and $H(t)$ may vary, while
\begin{equation}\label{eq:vol_cons}
D(t)^2 H(t) = \mathrm{const}.
\end{equation}
The initial diameter and height are, respectively, $D(0)=D_0$ and $H(0)=H_0$.
For convenience, let us introduce the radii $R(t)=D(t)/2$, $R_0=D_0/2$.
Let the initial radial expansion velocity be equal to the impact velocity $U_0$.
The pancake rests on a flat horizontal substrate. A thin layer of massless but viscous lubricant fills the gap between the pancake and the substrate. Its thickness is denoted by $h$ and dynamic viscosity by $\mu$.

Consider a small element of the pancake located at radius $r=R\xi$, with radial extent $\Delta r=R\Delta\xi$, circumferential extent $R\xi\Delta\varphi$, and height $H$. The balance between the inertial force and the viscous shear force exerted by the lubricant layer requires
\begin{equation}
\rho r R H\frac{\mathrm{d}^2 r}{\mathrm{d}t^2}\,\Delta\varphi\Delta\xi
=
-\mu\frac{r R}{h}\frac{\mathrm{d}r}{\mathrm{d}t}\,\Delta\varphi\Delta\xi.
\end{equation}
We further postulate that the boundary layer within the flattened droplet occupies its full height, so that
\begin{equation}
h \equiv H.
\end{equation}
Although the non-uniform distribution of viscous friction across the full thickness matters at early times, the dominant shearing effect at large $\beta$ is adequately described by a single characteristic velocity and thickness, i.e., a single value of the shear rate.

Setting $\xi=1$, introducing the kinematic viscosity $\nu=\mu/\rho$, non-dimensionalising lengths by $R_0$, velocities by $U_0$, rescaling time as
\begin{equation}\label{eq:tau}
\tau=t\frac{U_0}{R_0},
\end{equation}
and denoting
\begin{equation}
\tilde{\beta}(\tau)=\frac{R}{R_0},
\end{equation}
we find that the temporal evolution of the spreading factor is described by the initial-value problem for a second-order ODE,
\begin{align}
  &\frac{\mathrm{d}^2\tilde{\beta}}{\mathrm{d}\tau^2}
    = -\kappa\tilde{\beta}^4\,\frac{\mathrm{d}\tilde{\beta}}{\mathrm{d}\tau},
    \label{eq:ivp_nontense_a}\\
  &\tilde{\beta}(0) = 1, \label{eq:ivp_nontense_b}\\
  &\left.\frac{\mathrm{d}\tilde{\beta}}{\mathrm{d}\tau}\right|_{\tau=0}
    = \upsilon, \label{eq:ivp_nontense_c}
\end{align}
where $\upsilon$ is the initial spreading velocity scaled by $U_0$. The dimensionless parameter $\kappa=\nu R_0 U_0^{-1} H_0^{-2}$
characterises the relative importance of viscous friction and inertia. It is related to the Reynolds number $Re$ as
\begin{equation}
\kappa=2 \lambda^{-2} Re^{-1}, 
\end{equation}
where $\lambda=H_0/R_0$
is the initial aspect ratio of the pancake. 

Equation~\eqref{eq:ivp_nontense_a} integrates once analytically and, combined with the initial velocity condition \eqref{eq:ivp_nontense_c}, leads to a first-order equation
\begin{equation}\label{eq:betadot_nontense}
\frac{\mathrm{d}\tilde{\beta}}{\mathrm{d}\tau}
=
\upsilon+\frac{\kappa}{5}
-\frac{\kappa}{5}\tilde{\beta}^5.
\end{equation}
The maximum spreading factor, $\tilde{\beta}_{\max}$, is attained when the expansion velocity vanishes:
\begin{equation}\label{eq:betadot_condition}
\frac{\mathrm{d}\tilde{\beta}}{\mathrm{d}\tau}=0.
\end{equation}
By resolving \eqref{eq:betadot_nontense} and \eqref{eq:betadot_condition} with respect to $\tilde{\beta}$, we recover the well-known $1/5$-th power law,
\begin{equation}\label{eq:betamax_nontense}
\tilde{\beta}_{\max}
=
\left(1+\frac{5\upsilon}{\kappa}\right)^{1/5}.
\end{equation}

\subsection{The effect of Taylor--Culick retraction}

At the same time as the rim expands owing to the flattening of the pancake, if the surface tension is present, it acts to retract the rim towards the centre. In the simplest description, this retraction occurs at the Taylor--Culick velocity
\begin{equation}\label{eq:utc}
U_{TC}
=
\sqrt{\frac{2\gamma}{\rho H}}.
\end{equation}
Consequently, the spreading diameter is smaller than that predicted by the pancake model of the preceding subsection, as figure~\ref{fig:schemes}(\textit{c}) explains.
One must account for partial wetting and for the non-uniformity of the velocity profile across the liquid sheet. To incorporate these effects, \eqref{eq:utc} is multiplied by the correction factor $\omega\sqrt{(1-\cos\theta)/2}$ inspired by the analysis of \cite{Eggers_2010_jfm}. Here, $\theta$ is the contact angle, and $\omega$ is a constant dimensionless coefficient. The corrected retraction velocity becomes  
\begin{equation}\label{eq:utc_corr}
U_{TC,corr}
=
\omega \sqrt{\frac{\gamma (1-\cos\theta)}{\rho H}}.
\end{equation}
After non-dimensionalising \eqref{eq:utc_corr} by $U_0$, then subtracting it from the right-hand side of \eqref{eq:betadot_nontense}, introducing the dimensionless grouping $\sigma=\omega^2\gamma \rho^{-1} H_0^{-1} U_0^{-2} (1-\cos\theta)$ and using \eqref{eq:vol_cons},
we obtain an ODE for the spreading factor of a droplet under the simultaneous action of viscous friction and surface tension,
\begin{equation}
\frac{\mathrm{d}\beta}{\mathrm{d}\tau}
=
\upsilon+\frac{\kappa}{5}
-\frac{\kappa}{5}\beta^5
-\sqrt{\sigma}\,\beta.
\end{equation}
The parameter $\sigma$ is related to $We$ as
\begin{equation}
\sigma=\frac{2\omega^2(1-\cos\theta)}{\lambda We}.
\end{equation}

At the instant of maximum spreading, $\beta=\beta_{\max}$, the expansion velocity vanishes ($\mathrm{d}\beta/\mathrm{d}\tau$=0).
This yields the quintic equation
\begin{equation}\label{quintic_eqn}
\frac{\kappa}{5}\beta_{\max}^5
+\sqrt{\sigma}\,\beta_{\max}
-\left(\upsilon+\frac{\kappa}{5}\right)
=0.
\end{equation}
It has a unique positive real root, given by
\begin{equation}\label{eq:main_result_BR}
\beta_{\max}
=
\Pi_2^{1/4}
\operatorname{BR}\left(
-\frac{\Pi_1}{\Pi_2^{5/4}}
\right),
\end{equation}
where $\Pi_1$ and $\Pi_2$ are as defined in \eqref{eq:pi1pi2} with $p_1 = \lambda^2 \upsilon$, $p_2 = \lambda^{3/2}\omega$, and $\operatorname{BR}(\xi)$ denotes the Bring radical, defined as the unique real root of
\begin{equation}
x^5+x+\xi=0.
\end{equation}
The Bring radical is an odd, monotonically decreasing function of its real argument. Near $\xi=0$, it behaves as
\begin{equation}\label{eq:brasy1}
\operatorname{BR}(\xi)\sim-\xi,
\end{equation}
whereas, as $\xi\to\infty$,
\begin{equation}\label{eq:brasy2}
\operatorname{BR}(\xi)\sim-\xi^{1/5}.
\end{equation}
A sketch of $\operatorname{BR}(\xi)$ is shown in figure~\ref{fig:schemes}(\textit{d}).
A compact approximation of $\operatorname{BR}(\xi)$ to within $1\%$ accuracy is obtained by blending the two exact
asymptotes \eqref{eq:brasy1} and \eqref{eq:brasy2} in the form of
\begin{equation}\label{eq:brblend}
x_0 = \frac{-\xi}{\sqrt{1+\xi^{\frac{8}{5}}}},
\end{equation}
then applying one step of the Newton iteration to $f(x)=x^5+x+\xi$ using $x_0$ as the initial estimate for $x$. This procedure leads to \eqref{eq:main_result}, an explicit approximation in elementary functions.


\subsection{Asymptotic limits}

The crossover of asymptotes \eqref{eq:brasy1} and \eqref{eq:brasy2} occurs at $|\xi|=1$. When applied to the spreading factor solution \eqref{eq:main_result_BR}, this condition translates into $\Pi_1/\Pi_2^{5/4}=1$. At large $Re$, we therefore have $|\xi| \gg 1$ if $We^{1/2} \gg Re^{1/5}$ and $|\xi| \ll 1$ if $We^{1/2} \ll Re^{1/5}$. At small $Re$, we have $|\xi| \gg 1$ if $We^{1/2} \gg Re$ (i.e., $Oh \gg 1$) and $|\xi| \ll 1$ if $We^{1/2} \ll Re$ (i.e., $Oh \ll 1$). The large-$|\xi|$ asymptote simply reduces to 
\begin{equation}\label{eq:large_xi_asy}
\beta_{max} \sim \left(1+ \frac{5}{2} p_1 Re\right)^{\frac{1}{5}},
\end{equation}
which is identical to \eqref{eq:betamax_nontense}. The small-$|\xi|$ asymptote yields $\beta_{max} \sim \Pi_1/\Pi_2$ that can be expanded as
\begin{align}
  &\beta_{max} \sim \frac{1}{5 p_2} \sqrt{\frac{2}{1-\cos{\theta}}} \times Oh \quad \textrm{if} \quad Re \ll 1,
    \label{eq:asy_low1}\\
  &\beta_{max} \sim \frac{p_1}{2 p_2} \sqrt{\frac{2}{1-\cos{\theta}}} \times \sqrt{We} \quad \textrm{if} \quad Re \gg 1. \label{eq:asy_low2}
\end{align}
Note that $Re$ (or the viscosity) does not enter the last expression, which means that the maximum spreading at large $Re$ is insensitive to the exact value of $Re$ as long as $We \ll Re^{2/5}$. 

\section{Computational fluid dynamics (CFD) simulations}\label{sec:cfd}

\subsection{Method \& setup}

The numerical method is the same as that described by
\citet{Zharikov_2026_pof}, where the model was validated using the
maximum spreading diameter and particle-image-velocimetry measurements of the
flow inside the drop. The unsteady, laminar, incompressible
Navier--Stokes equations are solved for the liquid and gas phases in
ANSYS Fluent 2023 R1 using a two-dimensional axisymmetric volume-of-fluid
(VOF) formulation with geometric reconstruction and second-order discretization schemes. 

All simulations were
performed in the absence of gravity.
The computational domain was a $40\,\SI{}{\milli\metre}\times40\,\SI{}{\milli\metre}$ square.
The top and outer boundaries were pressure outlets, the centreline was the
axis of symmetry, and the bottom boundary was a no-slip wall.
The drop was initialised $3\,\SI{}{\milli\metre}$ above the wall.  Adaptive mesh
refinement was driven by the normalised VOF-gradient, with cells refined when
the dimensionless criterion exceeded 0.06. During the simulations, the mesh was adapted
every 20 time steps, with a maximum of six refinement levels. A constant time step of
$\Delta t=10^{-3}\,\SI{}{\milli\second}$ was used. Each calculation terminated
after $40\,000$ time steps, corresponding to a total physical time of
$40\,\SI{}{\milli\second}$.
The mesh after the initial
adaptation contained $3610$ cells, $7645$ faces, and the smallest cell size was as small as $15.625\,\SI{}{\micro\metre}$.

The liquid density $\rho_l=997.2\,$\SI{}{\kilo\gram\per\cubic\metre}, surface tension $\gamma=0.07246\,$\SI{}{\newton\per\metre}, initial drop diameter $D_0=2.582\,$\SI{}{\milli\metre} and static contact
angle $\theta_s=117.8\,$\SI{}{\degree} were kept constant across all simulations. These values were acquired from the
experimental dataset of \citet{Moze_2025_dib}.
The gas phase was air, with a constant density
$\rho_g=1.225\,$\SI{}{\kilo\gram\per\cubic\metre} and dynamic viscosity
$\mu_g=1.789\times10^{-5}\,$\SI{}{\pascal\second}.
Across the 58 simulations of drop impact on a hydrophobic surface, the impact
velocity $U_0$ and liquid dynamic viscosity $\mu_l$ varied over the ranges
$0.336$ to $10.61\,\mathrm{m\,s^{-1}}$ and
$4.43\times10^{-5}$ to $0.4319\,\mathrm{Pa\,s}$, respectively, to sample the ranges of $We=4$ to $4\,000$ and $Re=10$ to $30\,000$.

At every time step $t_n$, the wetted radius $R(t_n)$ was defined by the
radial position of the three-phase contact line, i.e. the intersection of the
liquid-gas interface with the solid wall. The spreading
diameter was calculated as $D(t_n)=2R(t_n)$. The maximum spreading diameter was
obtained directly from the discrete time history as
$D_{\max}=\max_{n\geq n_{\mathrm{imp}}}D(t_n)$. The maximum was identified
at the first spreading-receding transition, for which
$D(t_{n-1})<D(t_n)$ and $D(t_{n+1})\leq D(t_n)$.


\subsection{Spreading dynamics in the CFD simulations}

\begin{figure}
  \centerline{\includegraphics[scale=0.56]{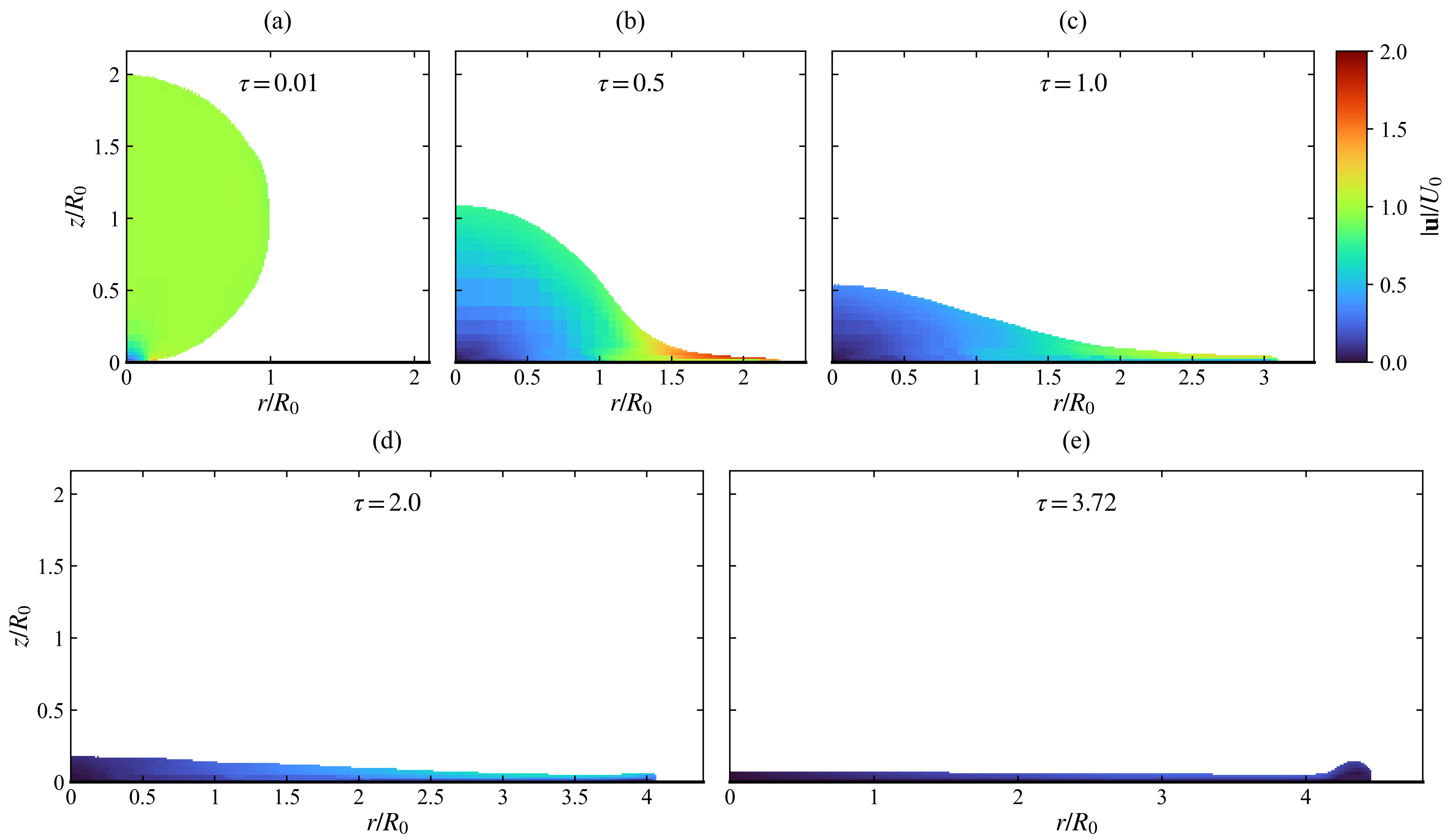}}
  \caption{Visualization of the spreading dynamics at $We=1000$, $Re=5000$. Axes $r/R_0$ and $z/R_0$ correspond to, respectively, radial and axial coordinates of the computational domain scaled by the initial radius of the droplet $R_0$. Time $\tau$ is dimensionless as in equation \eqref{eq:tau} and counted from the instant of collision, rather than the beginning of the simulation. The filled area in each plot indicates regions where the VOF function is greater than 0.5. Color corresponds to the velocity magnitude scaled by $U_0$.}
\label{fig:vseq}
\end{figure}

Before fitting the theoretical formula for the maximum spreading factor $\beta_{max}$ to the CFD data, let us examine the dynamics, affirm similarity with the theoretical description and explore limitations of the latter. To focus on large spreading, let us consider the case $We=1000$, $Re=5000$, which results in $\beta_{max}=4.448$. The images shown in figure~\ref{fig:vseq}(\textit{a}-\textit{e}) correspond to five different dimensionless time instants, starting from $\tau=0.01$ immediately after the collision and ending with the maximum spreading at $\tau=3.72$.  
Note that, in an experiment, this droplet would splash, since $We^{1/2}Re^{1/4}=266$ is well above the critical value of $57.7$ \citep{Mundo_1995_ijmf}, and possibly it would produce a corona \citep{Burzynski_2020jfm}. Axial symmetry of the simulation effectively suppressed those splashing transitions, although axisymmetric rim breakup was often observed during the receding stage.

The very initial stage (figure~\ref{fig:vseq}\textit{a}) 
topological transition from no contact to finite contact, 
followed by a very rapid expansion of the contact area.
At time $\tau=0.5$ (figure~\ref{fig:vseq}\textit{b}), the height of the drop is still larger than $R_0$ and its upmost point still moves down with the velocity slightly less than $U_0$. But at the same time, the radial extent of the contact spot is already as large as $2.2 R_0$, and the radial flow speed exceeds $1.5 U_0$. 
At this stage, the flow is similar to an impinging high-Reynolds-number jet, the fluid is strongly decelerated and deflected radially outward. The deflected flow spreads radially as a thin film along the surface. As boundary layers become thinner as the Reynolds number increases, the wall jet is also much thinner than the diameter of the jet. However, unlike the impinging jet, the impinging stage of the droplet-wall collision is strongly unsteady as the effective inflow rate varies on the time scale of $D_0/U_0$ (compare with the velocities at $\tau=1.0$ in figure~\ref{fig:vseq}\textit{c}).    
We do not attempt to describe this process theoretically.
The droplet starts to resemble our theoretical pancake geometry after $\tau=2.0$ (figure~\ref{fig:vseq}\textit{d}).
And, by the time $\tau=3.72$ (figure~\ref{fig:vseq}\textit{e}), fluid accumulates in the rim by the capillary action.

\subsection{Fitting theory to the CFD data}\label{sec:fitting}

Formula \eqref{eq:main_result} contains $p_1$ and $p_2$ as free parameters.
The values given in \eqref{eq:p1p2} were obtained by minimising the least-squares error in $\beta_{\max}$ relative to the CFD results, using tools from the SciPy library \citep{Virtanen_2020_nm}.
An initial estimate was obtained using the stochastic global optimisation method of differential evolution, after which the parameters were refined by least-squares optimisation using the Trust Region Reflective algorithm.

\begin{figure}
  \centerline{\includegraphics[scale=0.33]{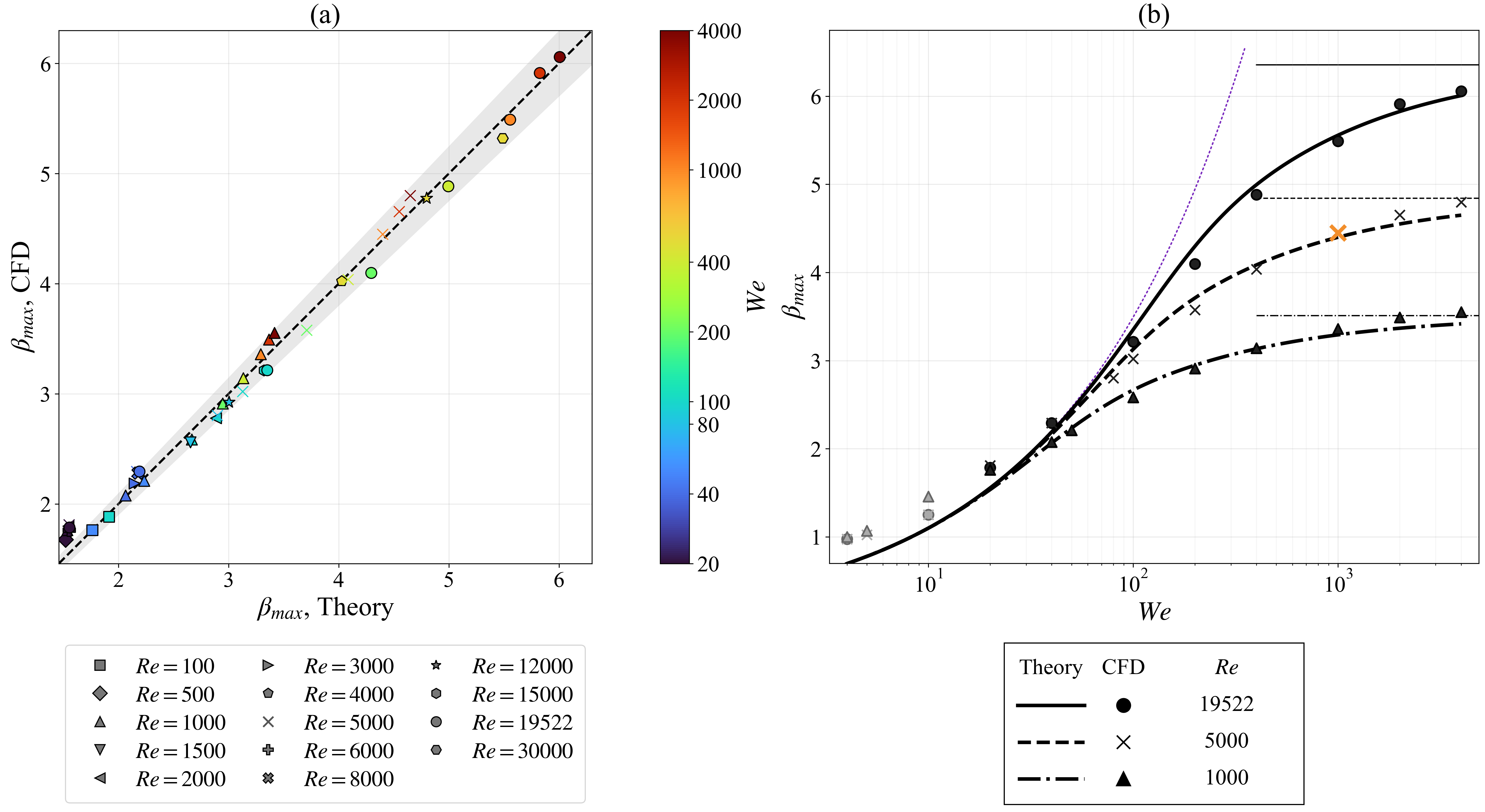}}
  \caption{Comparison between the CFD results and theoretical fit \eqref{eq:main_result}. (a) Parity plot of the CFD data points and the respective values by Eq. \eqref{eq:main_result}. Dashed line is the identity line. Gray shaded area is the 5\% deviation from the perfect agreement. 
  (b) Spreading factor as a function of $We$ at selected constant values of $Re$. Points show CFD data, thicker lines show the evaluation of \eqref{eq:main_result}, thinner horizontal lines correspond to the zero-surface-tension large-$Re$ asymptotic limit \eqref{eq:large_xi_asy}, thin dotted line is the large-$Re$ small-$|\xi|$ asymptote \eqref{eq:asy_low2}. A larger cross marks the regime which is visualized in figure~\ref{fig:vseq}. 
  }
\label{fig:fit}
\end{figure}

We postulate that $\beta_{\max}>1.5$ is sufficiently large for pancake to be accurate.
Consequently, only the 40 CFD data points satisfying this condition are retained for the fit.
The resulting fit is highly accurate, with $RMSE = 0.1244$, $MAPE = 4.00\%$, $MAE = 0.1038$, and $R^2 = 0.9901$, in terms of machine learning metrics.
Figure~\ref{fig:fit}(\textit{a}) shows a parity plot, with the CFD results on the vertical axis and the corresponding predictions of the fit \eqref{eq:main_result} on the horizontal axis.

Figure~\ref{fig:fit}(\textit{b}) shows $\beta_{\max}$ as a function of $We$ for three different values of $Re$.
Each theoretical curve approaches a distinct limit as $We\to\infty$, given by \eqref{eq:betamax_nontense}.
For smaller $We$, all curves approach the asymptote \eqref{eq:asy_low2}.
The CFD data agree closely with the theoretical curves at moderate and large $We$, but deviate for $We<20$, where $\beta_{\max}$ approaches unity.

\section{Conclusion}\label{sec:conclu}

We found that a simple dynamical description including inertia, viscous friction of a flattening droplet and Taylor--Culick retraction of the rim yields a concise yet accurate expression for the maximum spreading factor $\beta_{max}(We,Re,\theta)$ over a wide range of regimes where this quantity is appreciably greater than unity. This approach led to a remarkably short formula for $\beta_{max}$ via the Bring radical \eqref{eq:main_result_BR}, which in turn has allowed for a concise closed-form approximation \eqref{eq:main_result}. After calibrating its two coefficients against CFD simulations, the formula accurately reproduces the CFD values while recovering the expected large-$\beta_{max}$ asymptotic limits. 

\section*{Acknowledgements}
DK gratefully acknowledges the hospitality of ESPCI Paris provided through the Chaire Joliot programme, and thanks Laurent Duchemin for helpful discussions.
This research was financially supported by the Department of Education and Science of the Khanty-Mansi Autonomous Okrug - Yugra under Research Project No. 2026-289-01.





\bibliographystyle{unsrtnat}

\end{document}